\documentclass[aps,prd,twocolumn,superscriptaddress,nofootinbib,floatfix]{revtex4-2}
\usepackage{graphicx}
\usepackage{amsmath,amssymb}
\usepackage{xcolor}
\usepackage{booktabs}
\usepackage[colorlinks=true,linkcolor=blue,citecolor=blue,urlcolor=blue]{hyperref}

\newcommand{\dd}{{\rm d}}
\newcommand{\eV}{{\rm\ eV}}
\newcommand{\keV}{{\rm\ keV}}
\newcommand{\MeV}{{\rm\ MeV}}
\newcommand{\GeV}{{\rm\ GeV}}
\newcommand{\Lag}{{\mathcal L}}
\newcommand{\mphi}{m_\phi}
\newcommand{\yoS}{y_{1S}}
\newcommand{\ytS}{y_{2S}}
\newcommand{\yoP}{y_{1P}}
\newcommand{\ytP}{y_{2P}}
\newcommand{\Vone}{\langle \hat{V}_1\rangle}

\newcommand{\dB}{\delta_{\mathcal B}}
\newcommand{\Mfree}{\mathsf{M}}

\begin{document}

\title{A binding-corrected template for new-physics searches in $\mu e$ and $\nu e$ scattering at MUonE and DUNE}

\author{Harun Tragulpaibulkij}
\email{harun\_tgpk@kkumail.com}
\author{Nakorn Thongyoi}
\email{nakorn.thongyoi@gmail.com}
\author{Chakrit Pongkitivanichkul}
\email{chakpo@kku.ac.th}
\affiliation{Khon Kaen Particle Physics and Cosmology Theory Group (KKPaCT), Department of Physics, Faculty of Science, Khon Kaen University, 123 Mitraphap Rd, Khon Kaen 40002, Thailand}

\begin{abstract}
MUonE aims to measure the shape of the $\mu e$ differential cross section to 10
parts per million, and DUNE will use the $\nu e$ rate to normalise its neutrino flux at
the per-cent level. At this precision the binding of the target electrons is not
negligible, and a new-physics search in either process needs a template that
includes it. We show that the atomic binding correction to lepton--electron
scattering on a fixed target is fixed, for any $t$-channel operator,
by two coefficients set by the Lorentz structure and the propagator momentum, and by
two atomic numbers, the total binding energy $\epsilon_A$ and the one-body potential
$\Vone_A$. We derive this template by extending the weak-binding expansion recently
developed for the Standard Model processes, reproduce the known $\nu e$ and $\mu e$
results as special cases, and give the coefficients for a light scalar--pseudoscalar
pair coupled to leptons and for a kinetically mixed dark photon. The coefficients
differ between operators at order one, but the resulting template bias is below
$10^{-8}$ at MUonE and $2\times10^{-5}$ at DUNE for any signal within reach. What has
to be included is the Standard Model binding correction, which at MUonE distorts the
shape by up to $6.4\times10^{-5}$, six times the 10 ppm budget, so that $\Vone$ of the
target must be known to about one per cent. With the template in place, no region of
either model's parameter space is open to these experiments and closed to the
combination of $(g-2)_{e,\mu}$, stellar cooling and cosmology.
\end{abstract}

\maketitle

\section{Introduction}
\label{sec:intro}
High-energy leptons scattering on the atomic electrons of a fixed target provide some
of the cleanest observables in particle physics. The Deep Underground Neutrino
Experiment (DUNE) will use elastic $\nu_\mu e$ scattering in its liquid-argon near
detector to normalise the neutrino flux~\cite{DUNE:2015lol,DUNE_ND_CDR2021}, with
a projected uncertainty at the level of $2\%$~\cite{Marshall2020}. The MUonE
experiment at CERN will measure the shape of the elastic $\mu e$ differential cross
section on a light target to extract the hadronic running of the electromagnetic
coupling~\cite{MUonE2017,MUonE_LOI,MUonE_status}, which requires the theoretical
template to be controlled at the level of 10 parts per million
(ppm)~\cite{Banerjee2020theory}.

However, the target electron is not free. It has been shown that treating the electron
as bound shifts the cross section at order $\epsilon_A/m_e$, where $\epsilon_A$ is the
binding energy of the target atom~\cite{PlestidWise2024}. Using the virial theorem and
the Koltun sum rule~\cite{Koltun1972}, the shift can be written in terms of
$\epsilon_A$ and a single one-body matrix element, the expectation value $\Vone_A$
of the electron--nucleus potential. For $\nu e$ scattering on argon an accidental
cancellation makes the correction of order $10^{-4}$, far below the DUNE budget. For
$\mu e$ scattering on carbon the correction to the shape of the distribution reaches
several times $10^{-5}$ and must be included in any MUonE analysis.

Precision measurements of this kind are also probes of light new physics. The
sensitivity of MUonE to new mediators has been studied in an effective-field-theory
framework and for light scalars and vectors, with the conclusion that effects allowed
by existing bounds lie below the experimental sensitivity~\cite{Masiero2020,DevRodejohann2020}.
Those studies treat the electron as free, and the binding correction of
Ref.~\cite{PlestidWise2024} is given for the Standard Model (SM) operators only. Since
the binding correction and a possible new-physics signal enter at comparable size at
MUonE, a search at this precision needs a prescription for attaching the correction to
an arbitrary new operator, and it is not obvious that the SM factor can simply be
applied to the full cross section.

In this work we provide that prescription. We extend the weak-binding expansion of
Ref.~\cite{PlestidWise2024} to a general $t$-channel operator and find that the
correction for each term of the squared amplitude is fixed by two coefficients, which
depend on the Lorentz structure and on the momentum carried by the propagator, and by
two atomic numbers, $\epsilon_A$ and $\Vone_A$. We show that the template reproduces
the SM results of Ref.~\cite{PlestidWise2024} for $\nu e$ and $\mu e$ scattering, and
we give the coefficients for the operators generated by a scalar--pseudoscalar pair
coupled to charged leptons and neutrinos and by a kinetically mixed dark photon, with a
closed-form derivation for the light pseudoscalar. The coefficients differ between
operators at order one, so the correction does not factor out of a new-physics
template. We then quantify what this means in practice. Since the correction
multiplies the new-physics piece, the bias from using the SM factor throughout is a
product of two small numbers and is negligible for any signal within reach of DUNE or
MUonE. The template therefore tells an analysis exactly what has to be included, which
is the SM binding correction. At MUonE it exceeds the 10 ppm budget by a factor of six
at large momentum transfer and is larger than any shape distortion a light mediator
can produce without conflicting with other constraints, so the atomic input $\Vone_C$
must be known to about one per cent for the binding term to use no more than a tenth
of the budget. As an application we compute the DUNE and MUonE sensitivities to both
mediators with the template in place and compare them with the constraints from
$(g-2)_{e,\mu}$, stellar cooling and the effective number of relativistic species.
No region of the parameter space of either model is open to the scattering
experiments and closed to the combination of the existing bounds.

The paper is organised as follows. Section~\ref{sec:model} defines the two mediator
models and the benchmark coupling relation. Section~\ref{sec:binding} derives the
template, validates it against the SM results of Ref.~\cite{PlestidWise2024}, gives
the coefficients for the new-physics operators and states how the template is to be
used. Section~\ref{sec:observables} applies it to the MUonE and DUNE observables and
derives the resulting sensitivities, and Sec.~\ref{sec:g2} derives the constraints
from the anomalous magnetic moments. Section~\ref{sec:results} compares all
constraints in the coupling--mass plane. We finally conclude in
Sec.~\ref{sec:conclusion}.

\section{Models}
\label{sec:model}

\subsection{A scalar--pseudoscalar mediator pair}
\label{sec:model_SP}
We consider two real spin-0 fields, a scalar $S$ and a pseudoscalar $P$, with a common
mass $m_{S}=m_P\equiv\mphi$. Their couplings to the electron, the muon and the muon
neutrino are
\begin{multline} \label{eq:lagrangian}
    \Lag \supset S\big( \yoS\,\bar{e}e + \yoS\,\bar{\mu}\mu + \ytS\,\bar{\nu}_\mu\nu_\mu \big) \\
    + i P\big( \yoP\,\bar{e}\gamma^5 e + \yoP\,\bar{\mu}\gamma^5\mu + \ytP\,\bar{\nu}_\mu\gamma^5\nu_\mu \big),
\end{multline}
where $y_{1S,1P}$ are common to the charged leptons and $y_{2S,2P}$ are the neutrino
couplings. The factor $i$ makes the pseudoscalar term hermitian. Neutrinos are taken
to be Dirac fermions, so that the bilinears in Eq.~\eqref{eq:lagrangian} conserve
lepton number. For the left-handed SM neutrinos alone the same operators would be
Majorana mass-like couplings that violate lepton number, a case we do not consider. The charged-lepton couplings are taken flavour universal so that the
same $\yoS$ enters $\mu e$ scattering, $(g-2)_e$ and $(g-2)_\mu$.

The pseudoscalar coupling is tied to the scalar one by the benchmark relation
\begin{equation} \label{eq:benchmark}
    \yoP = \sqrt{3}\,\yoS, \qquad \ytP = \sqrt{3}\,\ytS ,
\end{equation}
which is the choice that cancels the leading one-loop contributions of $S$ and $P$ to
the charged-lepton anomalous magnetic moments in the limit $\mphi\ll m_\ell$
(Sec.~\ref{sec:g2}). It leaves three free parameters, $\yoS$, $\ytS$ and $\mphi$.

The operators in Eq.~\eqref{eq:lagrangian} are not invariant under
$SU(2)_L\times U(1)_Y$. In a complete theory $S\bar ee$ descends from the dimension-five
operator $S\bar L H e_R/\Lambda$. If its coefficient is aligned with the SM Yukawa
coupling, as is needed to avoid flavour-changing couplings of $S$~\cite{Batell2018},
then $\yoS\sim y_e\,v/\Lambda$ with $y_e=\sqrt2 m_e/v\approx 2.9\times10^{-6}$, and a
coupling of order $10^{-2}$ requires either $\Lambda\ll v$ or additional charged
states below the weak scale. The same holds for a Dirac neutrino coupling
$S\bar\nu\nu$. Constructions of this type have
been discussed in Ref.~\cite{Batell2018}. We do not attempt one here and treat
Eq.~\eqref{eq:lagrangian} as a low-energy parametrisation, keeping in mind that the
couplings we constrain below are far above their natural size.

\subsection{A dark photon}
\label{sec:model_DP}
As a comparison we consider a massive vector $A'_\alpha$ that mixes kinetically with
the photon. After diagonalisation it couples to the electromagnetic current with
strength $\varepsilon e$,
\begin{equation} \label{eq:dp_lagrangian}
    \Lag \supset \varepsilon e\, A'_{\alpha}\big( \bar{\mu}\gamma^\alpha\mu + \bar{e}\gamma^\alpha e\big),
\end{equation}
where $\varepsilon$ is the kinetic mixing parameter and $e=\sqrt{4\pi\alpha}$. The
free parameters are $\varepsilon$ and the mass $m_{A'}$. The dark photon does not
couple to neutrinos at tree level and therefore does not contribute to $\nu_\mu e$
scattering.

\section{The binding-corrected template}
\label{sec:binding}
This section derives the template. The kinematics, the phase-space formula and the sum
rules are those of Ref.~\cite{PlestidWise2024}, to which we refer for their derivation.
What is new is the formulation for an arbitrary $t$-channel operator, which requires
the propagator momentum to be chosen with care, its validation against the SM results,
and the coefficients for the operators of Sec.~\ref{sec:model}.

\subsection{Weak-binding expansion}
\label{sec:expansion}
Consider a lepton $\ell(k)$ of energy $\omega$ and mass $m_\ell$ ($m_\ell=0$ for a
neutrino) scattering on an electron bound in an atom $A$ at rest,
$\ell(k)+A\to\ell(k')+e^-(p')+B^+$, summed over all final states $B^+$ of the residual
ion. At leading order in the fine-structure constant the bound electron enters as a
plane wave of three-momentum $\mathbf p$, with $|\mathbf p|\sim\alpha m_e$, and
on-shell energy $E=\sqrt{m_e^2+\mathbf p^2}$, removed from the atom with separation
energy $\epsilon>0$. Energy and momentum conservation then read
\begin{gather}
    p^\mu + k^\mu + \tilde V u^\mu = p'^\mu + k'^\mu , \nonumber\\
    \tilde V \equiv m_e - \epsilon - E \simeq -\epsilon - \frac{\mathbf p^2}{2m_e}, \label{eq:conservation}
\end{gather}
where $u^\mu=(1,\mathbf 0)$ is the four-velocity of the atom. The recoil energy of the
ion, of order $\epsilon\, m_e/m_A$, is neglected. Since $|\mathbf p|/m_e$ and
$\epsilon/m_e$ are both of order $\alpha$, the expansion parameter is
$\epsilon_A/m_e$, and the corrections to the final-state phase space are suppressed
by the further factor $m_e/\omega$~\cite{PlestidWise2024}. The differential cross
section in the outgoing electron energy $E'$ can therefore be written as
\begin{gather}
    \frac{\dd\sigma}{\dd E'} \simeq \frac{1}{32\pi\,\omega^2}\int\dd\epsilon\int\frac{\dd^3p}{(2\pi)^3}\,
    S_A(\epsilon,\mathbf p) \nonumber\\
    \qquad\times\frac{1}{E}\,\Big\langle \tfrac{1}{2}\textstyle\sum_{\rm spins}|\Mfree|^2\Big\rangle_{\hat{\mathbf p},\varphi'} , \label{eq:xsec_bound}
\end{gather}
where $S_A$ is the atomic spectral function normalised to $\int\dd\epsilon\,\dd^3p\,S_A/(2\pi)^3=Z_A$,
$\Mfree$ is the free $2\to2$ amplitude evaluated with the kinematics of
Eq.~\eqref{eq:conservation}, and the average runs over the direction $\hat{\mathbf p}$
of the bound electron and the azimuth $\varphi'$ of $\mathbf p'$ about the total
momentum $\mathbf p+\mathbf k$. For $\mu e$ scattering the flux factor $1/\omega$ is
replaced by $1/|\mathbf k|$ and a further factor $1/2$ averages the muon spin.

The amplitude depends on the six invariants $p\cdot k$, $p\cdot p'$, $k\cdot k'$,
$p\cdot k'$, $k\cdot p'$ and $p'\cdot k'$. Squaring Eq.~\eqref{eq:conservation}
relates them to the free ones, for instance
\begin{gather}
    p'\cdot k' = p\cdot k + \tilde V (E+\omega) + \tfrac12 \tilde V^2 , \nonumber\\
    k\cdot k' = p\cdot p' + m_\ell^2 - m_e^2 + \tilde V (E'-E) - \tfrac12\tilde V^2 , \label{eq:invariants}
\end{gather}
and the remaining products follow from $p\cdot k'=p\cdot(p+k+\tilde Vu-p')$ and
$k\cdot p'=k\cdot(p+k+\tilde Vu-k')$. Two points decide the size of the correction.
First, products of two large momenta such as $p'\cdot k'$ are of order $m_e\omega$
rather than $\omega^2$ because of Eq.~\eqref{eq:invariants}, so the $\tilde V\omega$
term is a relative correction of order $\tilde V/m_e$ and not $\tilde V/\omega$.
Second, the momentum flowing through a $t$-channel propagator is
$q=k-k'$, fixed by the free lepton line, and $q^2=(k-k')^2$ differs from
$(p-p')^2$ by $-2\tilde V(E'-E)$ at this order. Since $q^2\simeq-2m_eE'$, the difference is a relative shift of $-\tilde V/m_e$ in
$q^2$ and of $+2\tilde V/m_e=-2\epsilon/m_e-\mathbf p^2/m_e^2$ in $1/q^4$, i.e.\ a
shift of $(-1,-2)$ in the coefficients $(a,b)$ defined below. Expanding the propagator
in $(p-p')^2$ instead of $(k-k')^2$ would therefore turn the correction to the leading
QED term from $+(3\epsilon_A+\Vone_A)/Z_Am_e$ into $-(5\epsilon_A+\Vone_A)/Z_Am_e$,
with the opposite sign. The two choices coincide for a free electron and are easy to
confuse.

We expand $(1/E)\sum|\Mfree|^2$ to first order in $\epsilon$ and to second order in
$\mathbf p$, average over $\hat{\mathbf p}$ and $\varphi'$, and write the result for
each term $i$ of the squared amplitude as
\begin{gather}
    \frac{1}{E}\Big\langle\textstyle\sum_{\rm spins}|\Mfree|^2_{(i)}\Big\rangle
    \simeq \frac{1}{m_e}\sum_{\rm spins}|\Mfree|^2_{0,(i)} \nonumber\\
    \qquad\times\Big[ 1 + a_i\,\frac{\mathbf p^2}{m_e^2} + b_i\,\frac{\epsilon}{m_e}\Big], \label{eq:ab_def}
\end{gather}
where the subscript $0$ denotes the free amplitude for an electron at rest. Terms
linear in $\mathbf p$ vanish in the angular average. Using the sum rules of
Ref.~\cite{PlestidWise2024},
\begin{gather}
    \int\dd\epsilon\!\int\!\frac{\dd^3p}{(2\pi)^3}\frac{\mathbf p^2}{2m_e}S_A = \langle\hat T\rangle_A=\epsilon_A,
    \nonumber\\
    \int\dd\epsilon\!\int\!\frac{\dd^3p}{(2\pi)^3}\,\epsilon\, S_A = 3\epsilon_A + \Vone_A, \label{eq:sumrules}
\end{gather}
where the first is the virial theorem and the second is the Koltun sum
rule~\cite{Koltun1972} combined with the virial theorem, the fractional binding
correction of the term $i$, per target electron, becomes
\begin{equation} \label{eq:master}
    \dB^{(i)} = \frac{2a_i\,\epsilon_A + b_i\,\big(3\epsilon_A + \Vone_A\big)}{Z_A m_e}.
\end{equation}
Equation~\eqref{eq:master} is the template. The coefficients $(a_i,b_i)$ depend on
the Lorentz structure of the operator, on the propagator, and in general on $t$, while
the atomic input enters only through $\epsilon_A$ and $\Vone_A$, which are properties
of the target and not of the process. For a new operator the prescription is therefore
the following. Write the free squared amplitude in terms of the six invariants, with
every propagator carrying $q=k-k'$, construct the invariants from
Eq.~\eqref{eq:conservation} for a bound electron of momentum $\mathbf p$ and separation
energy $\epsilon$, average over $\hat{\mathbf p}$ and $\varphi'$, read off $(a_i,b_i)$
from Eq.~\eqref{eq:ab_def}, and insert them into Eq.~\eqref{eq:master} with the
tabulated $\epsilon_A$ and $\Vone_A$ of the target. The remainder of this section
carries out these steps. We evaluate $(a_i,b_i)$ numerically: the invariants are constructed from
Eq.~\eqref{eq:conservation} in 40-digit arithmetic, the angular averages are done by
Gauss--Legendre and trapezoidal quadrature, which are exact for the polynomial angular
dependence at this order, and the coefficients are extracted by finite differences.

\subsection{Standard Model operators}
\label{sec:binding_SM}
\begin{figure*}[t]
    \centering
    \includegraphics[width=\textwidth]{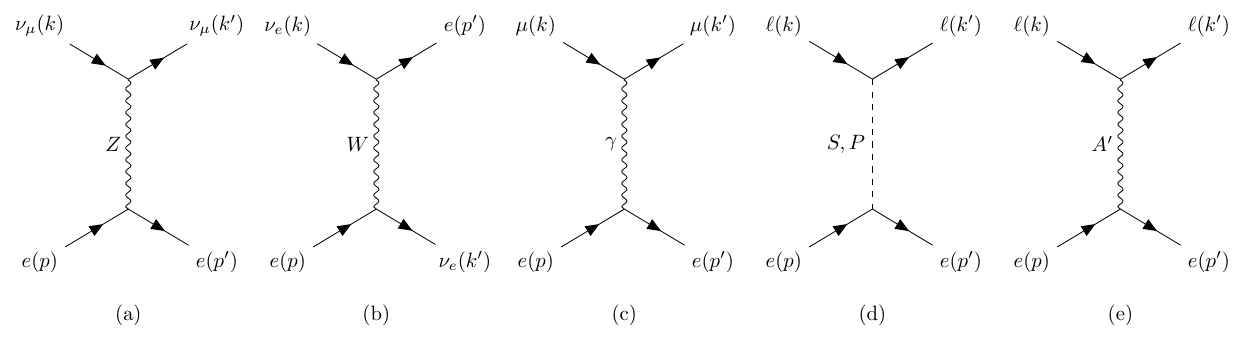}
    \caption{Tree-level diagrams for the processes in this section and the next, with
    the momentum labels used throughout: (a) $\nu_\mu e\to\nu_\mu e$ by $Z$ exchange,
    treated as the four-fermion interaction of Eq.~\eqref{eq:M_nu_SM}; (b) the
    charged-current contribution to $\nu_e e\to\nu_e e$, which is absent for $\nu_\mu$
    and, after a Fierz rearrangement at $|q^2|\ll m_W^2$, takes the form of (a) with
    $c_L\to c_L+1$; (c) $\mu e\to\mu e$ by photon exchange; (d) exchange of the scalar
    $S$ or the pseudoscalar $P$ between a charged lepton $\ell=e,\mu$ and the electron,
    or between $\nu_\mu$ and the electron; (e) dark-photon exchange. The bound electron
    carries $p$ with $|\mathbf p|\sim\alpha m_e$. In (a) and (c)--(e) the momentum
    transfer is $q=k-k'$.}
    \label{fig:diagrams}
\end{figure*}

\textbf{For $\nu_\mu e$ scattering} (see Fig.~\ref{fig:diagrams}(a)), the free amplitude at
$|q^2|\ll m_Z^2$ is the four-fermion interaction
\begin{gather}
    \Mfree=-\sqrt8\, G_F\,\big[\bar u_{k'}\gamma^\mu P_L u_k\big] \nonumber\\
    \qquad\times\big[\bar u_{p'}\gamma_\mu(c_LP_L+c_RP_R)u_p\big], \label{eq:M_nu_SM}
\end{gather}
with $c_L=-\tfrac12+\sin^2\theta_W$ and $c_R=\sin^2\theta_W$, which gives
\begin{gather}
    \sum_{\rm spins}|\Mfree|^2 = 128\,G_F^2\Big[ c_L^2\,(k\cdot p)(k'\cdot p') \nonumber\\
    \qquad + c_R^2\,(k\cdot p')(k'\cdot p) - c_Lc_R\, m_e^2\,(k\cdot k')\Big]. \label{eq:M2_nu_SM}
\end{gather}
\textbf{For $\nu_e e$ scattering} (see Fig.~\ref{fig:diagrams}(b)), the charged current adds one to $c_L$. The sign of $c_L$
changes the size of the SM cross section but not the binding coefficients, so the
result below holds for either flavour. For both the $c_L^2$ and $c_R^2$ terms we find
$a=1/3$ and $b=-1$, up to corrections of order $m_e/\omega$, so that
\begin{equation} \label{eq:nu_binding}
    \dB^{\rm SM}(\nu e) = -\frac{\tfrac73\epsilon_A + \Vone_A}{Z_A m_e},
\end{equation}
which is Eq.~(43) of Ref.~\cite{PlestidWise2024}. The $c_Lc_R$ term is suppressed by
$m_e/\omega$ and carries a different coefficient, which is irrelevant at the present
level. For argon, with $\epsilon_{\rm Ar}=14.40\keV$~\cite{NIST_ASD} and
$\Vone_{\rm Ar}=-34.2\keV$ from Hartree--Fock radial expectation
values~\cite{Mann1968,PlestidWise2024}, Eq.~\eqref{eq:nu_binding} gives
$\dB^{\rm SM}=+6.5\times10^{-5}$. The two terms cancel to one part in fifty, so the
result is sensitive to the atomic inputs at that level: a shift of $0.9\%$ in
$\Vone_{\rm Ar}$ brings the magnitude to $10^{-4}$ and a shift of $2\%$ reverses the
sign. The magnitude is therefore bounded by $10^{-4}$ for inputs known to a per cent,
while the sign is not determined at any precision the inputs can currently claim.
Eq.~(46) of Ref.~\cite{PlestidWise2024} prints $-6\times10^{-5}$ for the same inputs,
but the bracket as printed there, $-[\tfrac73(1.57)-3.71]\times10^{-3}$, evaluates to
$+5\times10^{-5}$, so we take the sign in that equation to be a misprint and the
magnitude to be the one quoted here. The cancellation depends on the isotropic angular
average $\langle\cos^2\theta\rangle=1/3$ over the direction of the bound electron, which
fixes the coefficient $\tfrac73$. With $\langle\cos^2\theta\rangle=1/2$ the coefficient
would be $2$ and the argon correction $5.9\times10^{-4}$, an order of magnitude larger.

\textbf{For $\mu e$ scattering} (see Fig.~\ref{fig:diagrams}(c)), the free QED amplitude
$\Mfree=(e^2/q^2)[\bar u_{k'}\gamma^\mu u_k][\bar u_{p'}\gamma_\mu u_p]$ gives
\begin{gather}
    \sum_{\rm spins}|\Mfree|^2_{\rm QED} = \frac{32e^4}{q^4}\big[(k\cdot p')(k'\cdot p) + (k\cdot p)(k'\cdot p') \nonumber\\
    \qquad - m_e^2(k\cdot k') - m_\mu^2(p\cdot p') + 2m_e^2m_\mu^2\big]. \label{eq:M2_QED}
\end{gather}
The two terms bilinear in $k$ and $k'$ give $(a,b)=(0,1)$, and the $m_\mu^2$ term
gives $(a,b)=(\tfrac13,2)$ relative to its own free value, so that in total
$a=-f/3$ and $b=1-f$. Writing
$f(t)=m_\mu^2(p\cdot p')_0/[(p\cdot k)_0^2+(p\cdot k')_0^2-m_\mu^2(p\cdot p')_0]$
for the fraction of the free squared amplitude carried by the $m_\mu^2$ term, the
total is
\begin{equation} \label{eq:qed_binding}
    \dB^{\rm QED}(t) = \frac{3\epsilon_A + \Vone_A}{Z_A m_e} - f(t)\,\frac{\tfrac{11}{3}\epsilon_A + \Vone_A}{Z_A m_e},
\end{equation}
which reproduces Eq.~(54) of Ref.~\cite{PlestidWise2024}. The first term is a
normalisation shift and drops out of a shape measurement. The second is the shape
correction. For carbon, with $\epsilon_C=1.03\keV$ and $\Vone_C=-2.40\keV$~\cite{NIST_ASD,Mann1968,PlestidWise2024},
the two coefficients are $2.25\times10^{-4}$ and $4.49\times10^{-4}$. The function
$f(t)$ grows from zero at $t\to0$ to $0.15$ at the kinematic end point, so the shape
correction reaches $-6.5\times10^{-5}$ at the largest momentum transfer accepted by
MUonE.

\subsection{New-physics operators}
\label{sec:binding_BSM}
The same procedure applies to each term of the squared amplitude with the mediators of
Sec.~\ref{sec:model}, Fig.~\ref{fig:diagrams}(d) and (e). For $\mu e$ scattering the
terms are the interference of the scalar exchange (d) with the photon exchange (c), the
scalar and pseudoscalar squares, and for the dark photon the interference of (e) with
(c) and the square,
\begin{gather}
    \sum|\Mfree|^2_{{\rm QED}\times S} = -\eta\,\frac{32e^2\yoS^2 m_e m_\mu}{q^2(q^2-\mphi^2)} \nonumber\\
    \qquad\times\Big[k\cdot p + k\cdot p' + k'\cdot p + k'\cdot p'\Big], \label{eq:M2_int}\\
    \sum|\Mfree|^2_{S^2} = \frac{16\yoS^4}{(q^2-\mphi^2)^2}\big[(k\cdot k')(p\cdot p') \nonumber\\
    \qquad + m_e^2(k\cdot k') + m_\mu^2(p\cdot p') + m_e^2m_\mu^2\big], \label{eq:M2_S}\\
    \sum|\Mfree|^2_{P^2} = \frac{16\yoP^4}{(q^2-\mphi^2)^2}\big[(k\cdot k')(p\cdot p') \nonumber\\
    \qquad - m_e^2(k\cdot k') - m_\mu^2(p\cdot p') + m_e^2m_\mu^2\big], \label{eq:M2_P}\\
    \sum|\Mfree|^2_{A'} = \sum|\Mfree|^2_{\rm QED}\times\Big[\frac{2\varepsilon^2 q^2}{q^2-m_{A'}^2} \nonumber\\
    \qquad + \frac{\varepsilon^4 q^4}{(q^2-m_{A'}^2)^2}\Big], \label{eq:M2_DP}
\end{gather}
where $\eta=Q_\mu Q_e=+1$ for a $\mu^-$ beam and $-1$ for $\mu^+$. The QED--pseudoscalar
and scalar--pseudoscalar interferences vanish because the trace over a lepton line
with a single $\gamma^5$ vanishes, and the $q_\alpha q_\beta/m_{A'}^2$ part of the
dark-photon propagator drops by current conservation. We checked all of
Eqs.~\eqref{eq:M2_nu_SM}--\eqref{eq:M2_DP} against explicit Dirac traces at random
kinematic points. The interference in Eq.~\eqref{eq:M2_int} is negative for $\mu^-$
because the photon exchange between like charges is repulsive while scalar exchange
is attractive.

One case can be done by hand and shows how the coefficients arise. For a light
pseudoscalar, $\mphi^2\ll|q^2|$, and neglecting $m_e^2$ in the bracket of
Eq.~\eqref{eq:M2_P}, the numerator is $(p\cdot p')(k\cdot k'-m_\mu^2)$. Since
$k\cdot k' = m_\mu^2 - q^2/2$ exactly, and Eq.~\eqref{eq:invariants} gives
$p\cdot p' = -q^2/2 - \tilde V E'$ up to terms suppressed by $m_e/E'$, the ratio to
the free value is
\begin{gather}
    \frac{(p\cdot p')(k\cdot k'-m_\mu^2)}{q^4}\Big/\frac14 = 1 + \frac{2\tilde V E'}{q^2} \nonumber\\
    \simeq 1 - \frac{\tilde V}{m_e} = 1 + \frac{\epsilon}{m_e} + \frac{\mathbf p^2}{2m_e^2},
\end{gather}
where we used $q^2\simeq -2m_eE'$ in the correction term. The flux factor
$1/E\simeq(1-\mathbf p^2/2m_e^2)/m_e$ cancels the $\mathbf p^2$ term, so
$(a,b)=(0,1)$ for the light pseudoscalar, independent of $t$. This is the numerical
result in Table~\ref{tab:coeffs} to twelve digits. The scalar square differs by the
sign of the $m_\mu^2(p\cdot p')$ term, which no longer cancels against the $q^4$ and
introduces a $t$ dependence, and the interference term carries $(a,b)=(\tfrac1{12},\tfrac32)$
in the light limit.

\begin{table}[t]
\caption{Binding coefficients of Eq.~\eqref{eq:ab_def} and the resulting fractional
correction of Eq.~\eqref{eq:master} for each term of the squared amplitude. Upper
block: $\mu e$ scattering at $E_\mu=160\GeV$ on carbon, evaluated at $t=-0.109\GeV^2$.
Lower block: $\nu_\mu e$ scattering at $\omega=2.5\GeV$ on argon, evaluated at
$E'=1\GeV$; masses in the first column are $\mphi$ or $m_{A'}$. ``Light'' means $\mphi^2\ll|t|$. For a light dark photon the correction is
identical to the QED one, as it must be, since the amplitude is then a rescaling of
the photon exchange.}
\label{tab:coeffs}
\centering
\setlength{\tabcolsep}{4pt}
\begin{tabular}{lrrr}
\toprule
term & $a$ & $b$ & $\dB^{(i)}\,[10^{-4}]$ \\
\midrule
QED (SM)              & $-0.030$ & $0.911$ & $1.85$ \\
QED$\times S$, light           & $0.083$  & $1.500$ & $3.94$ \\
$S^2$, light                   & $0.097$  & $1.291$ & $3.56$ \\
$P^2$, light                   & $0$      & $1$     & $2.25$ \\
$A'$ (both terms), light       & $-0.030$ & $0.911$ & $1.85$ \\
QED$\times S$, $100\MeV$ & $0.030$  & $1.416$ & $3.39$ \\
$S^2$, $100\MeV$         & $0.032$  & $1.123$ & $2.74$ \\
$P^2$, $100\MeV$         & $-0.049$ & $0.832$ & $1.54$ \\
QED$\times A'$, $100\MeV$ & $-0.053$ & $0.827$ & $1.51$ \\
$A'^2$, $100\MeV$       & $-0.074$ & $0.743$ & $1.18$ \\
\midrule
$\nu_\mu e$, SM        & $0.333$  & $-1.000$ & $0.65$ \\
$\nu_\mu e$, $S$ or $P$, light & $0$ & $1$ & $9.78$ \\
$\nu_\mu e$, $S$, $\mphi=10\MeV$ & $-0.052$ & $0.822$ & $6.42$ \\
$\nu_\mu e$, $S$, $\mphi=100\MeV$ & $0.218$ & $-0.815$ & $-1.15$ \\
\bottomrule
\end{tabular}

\end{table}

\begin{figure}[t]
    \centering
    \includegraphics[width=\columnwidth]{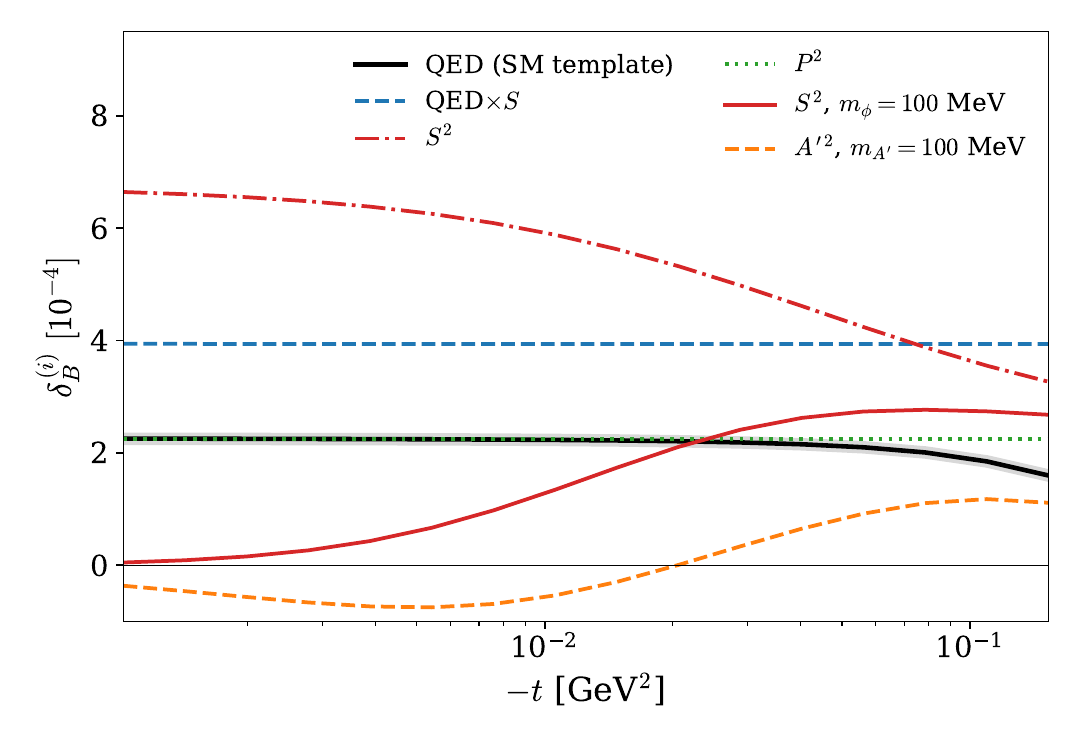}
    \caption{Fractional binding correction $\dB^{(i)}$ of Eq.~\eqref{eq:master} for
    each term of the $\mu e$ squared amplitude on a carbon target at $E_\mu=160\GeV$,
    as a function of the momentum transfer over the MUonE acceptance. Light mediators
    unless a mass is given. The grey band under the QED curve is Eq.~(54) of
    Ref.~\cite{PlestidWise2024}, which neglects terms of order $m_e^2/|t|$.}
    \label{fig:binding_operators}
\end{figure}

Table~\ref{tab:coeffs} collects the coefficients at the momentum transfer
$t=-0.109\GeV^2$ where the integrand of the hadronic vacuum-polarisation extraction
peaks~\cite{MUonE_status}, and Fig.~\ref{fig:binding_operators} shows the carbon
correction as a function of $t$ over the MUonE acceptance. The coefficients differ
between operators at order one. For the light scalar exchange in $\nu_\mu e$
scattering on argon the correction is $+9.8\times10^{-4}$, fifteen times the SM value,
because the accidental cancellation in Eq.~\eqref{eq:nu_binding} does not occur for
$(a,b)=(0,1)$. The binding correction therefore does not factor out of a template of
the form $\dd\sigma_{\rm SM}(1+\dB^{\rm SM})(1+\delta_{\rm BSM})$.

The template also says how large the consequence is for an experiment. The
binding-corrected cross section is
\begin{equation} \label{eq:template}
    \frac{\dd\sigma}{\dd t} = \frac{\dd\sigma_{\rm SM}}{\dd t}\Big[1 + \dB^{\rm SM}(t)\Big]
    + \sum_{i\in{\rm BSM}} \frac{\dd\sigma_{(i)}}{\dd t}\Big[1 + \dB^{(i)}(t)\Big],
\end{equation}
and the error made by using $\dB^{\rm SM}$ for every term is
$\sum_i\delta_{(i)}(\dB^{(i)}-\dB^{\rm SM})$, with $\delta_{(i)}$ the fractional
new-physics contribution. At MUonE any allowed $\delta_{(i)}$ is below $10^{-5}$
(Sec.~\ref{sec:muone}), and $|\dB^{(i)}-\dB^{\rm SM}|\lesssim4.5\times10^{-4}$, so the
bias is below $10^{-8}$. At DUNE, $\delta_{(i)}\lesssim2\times10^{-2}$ and the bias is
below $2\times10^{-5}$, against a budget of $2\%$. Relative to the budget the bias is
the operator spread itself, $4\times10^{-4}$ at MUonE and $9\times10^{-4}$ at DUNE,
independent of the experiment. In both cases the new-physics
piece can be evaluated with free electrons, and the template reduces to the SM term
$\dB^{\rm SM}(t)$ together with a statement of its uncertainty. We quantify both in
the next section.

\section{Application: MUonE and DUNE observables}
\label{sec:observables}
Throughout this section the new-physics pieces are evaluated with the free
kinematics, $(p\cdot k)_0=m_e\omega$, $(p\cdot p')_0=m_e^2-t/2$,
$(p\cdot k')_0=(p\cdot k)_0+t/2$, $(k\cdot k')=m_\ell^2-t/2$ and $t=2m_e^2-2m_eE'$,
which is justified by the estimate at the end of Sec.~\ref{sec:binding_BSM}. All
couplings are physical, $e=\sqrt{4\pi\alpha}$ with $\alpha=1/137.036$. Since
$\delta$ is a ratio of a new-physics amplitude to a QED one while $\yoS$ and
$\varepsilon$ are physical couplings, the normalisation of $e$ enters the bounds
directly. Relative to QED the quartic new-physics terms carry a factor
$1/e^4\approx119$ and the interference a factor $1/e^2\approx10.9$, so a convention
with $e=1$ would understate them by these amounts.

\subsection{MUonE}
\label{sec:muone}
MUonE will scatter the $160\GeV$ muons of the CERN M2 beam on the atomic electrons of
thin low-$Z$ targets and measure the angles of both outgoing
particles~\cite{MUonE_LOI,MUonE_status}. The centre-of-mass energy is
$\sqrt s=418\MeV$, the elastic end point is $t_{\min}=-(s-m_\mu^2)^2/s=-0.153\GeV^2$ up to terms of
order $m_e^2$,
and the acceptance $\theta_e<32\,$mrad corresponds to $E_e>1\GeV$, i.e.\
$-t>2m_e\times1\GeV=1.02\times10^{-3}\GeV^2$. Only the shape of the distribution is
measured, with a target systematic accuracy of 10 ppm~\cite{Banerjee2020theory,MUonE_status}.
We take carbon as the target, for which the atomic inputs are
available~\cite{PlestidWise2024}. The design papers consider beryllium or carbon
plates~\cite{MUonE2017,MUonE_status}. For beryllium, $\epsilon_{\rm Be}=0.399\keV$
from the NIST ionisation energies~\cite{NIST_ASD} and $\Vone_{\rm Be}=-0.915\keV$
from a Hartree--Fock calculation~\cite{pyscf} (the same calculation gives
$-2.398\keV$ for carbon and $-34.15\keV$ for argon, reproducing the inputs of
Ref.~\cite{PlestidWise2024} taken from Ref.~\cite{Mann1968}). The shape coefficient
$(\tfrac{11}{3}\epsilon_A+\Vone_A)/Z_Am_e$ is then $2.7\times10^{-4}$ against
$4.5\times10^{-4}$ for carbon, so every binding number in this section scales by
$0.60$ for a beryllium target. The M2 beam provides muons of both charges and the
collaboration plans to use both~\cite{MUonE2017}. We show results for $\mu^-$, i.e.\
$\eta=+1$ in Eq.~\eqref{eq:M2_int}. For $\mu^+$ the interference term changes sign and
the bounds below change by less than the width of the lines in the figures.

A fractional correction $\delta(t)$ to the differential cross section enters a shape
measurement only through its variation across the accepted range. We therefore define
the shape observable
\begin{gather}
    \Delta(t) \equiv \delta(t) - \langle\delta\rangle_\sigma, \nonumber\\
    \langle\delta\rangle_\sigma = \frac{\int_{t_{\min}}^{t_{\max}}\dd t\,\delta(t)\,\dd\sigma_0/\dd t}{\int_{t_{\min}}^{t_{\max}}\dd t\,\dd\sigma_0/\dd t}, \label{eq:shape}
\end{gather}
where $\dd\sigma_0/\dd t$ is the leading-order QED cross section and the integrals run
over the acceptance. A template fit with nuisance parameters, as performed for the
hadronic running in Ref.~\cite{MUonE_status} and for new physics in
Ref.~\cite{DevRodejohann2020}, would weight the bins differently, but
Eq.~\eqref{eq:shape} captures the relevant scaling and we use
$\max_t|\Delta(t)|<10^{-5}$ as the sensitivity criterion.

\begin{figure}[t]
    \centering
    \includegraphics[width=\columnwidth]{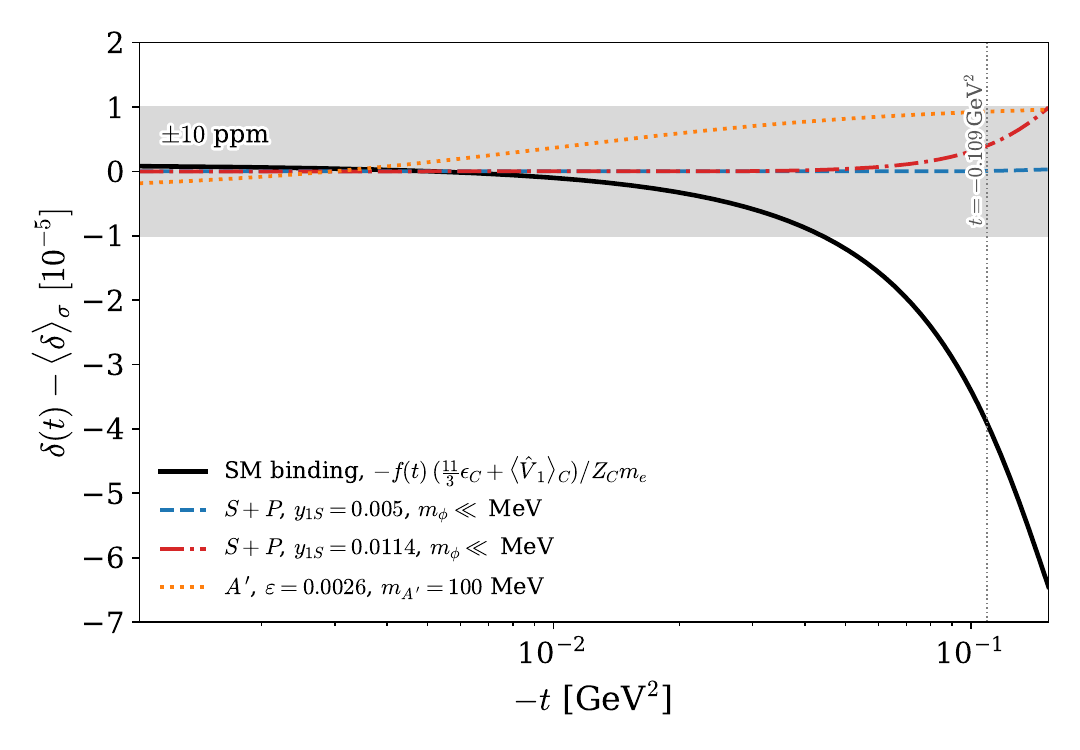}
    \caption{Shape deviation $\Delta(t)$ of Eq.~\eqref{eq:shape} at MUonE for a carbon
    target and $E_\mu=160\GeV$. Black: the SM binding correction of
    Eq.~\eqref{eq:qed_binding}. Blue and red: the scalar--pseudoscalar mediator with
    $\yoP=\sqrt3\yoS$, $\mphi\ll1\MeV$ and two values of $\yoS$, where the red curve
    saturates the 10 ppm criterion. Orange: a dark photon at the MUonE sensitivity
    limit for $m_{A'}=100\MeV$. The grey band is $\pm10$ ppm, and the vertical line
    marks $t=-0.109\GeV^2$, the peak of the hadronic-vacuum-polarisation integrand.}
    \label{fig:muone_shape}
\end{figure}

We first apply Eq.~\eqref{eq:shape} to the SM binding correction of
Eq.~\eqref{eq:qed_binding}. The normalisation term drops out and the shape term,
shown in black in Fig.~\ref{fig:muone_shape}, ranges from $+0.8\times10^{-6}$ at small
$|t|$ to $-6.4\times10^{-5}$ at $t_{\min}$, and is $-4.0\times10^{-5}$ at the peak of the
hadronic-vacuum-polarisation integrand, $t=-0.109\GeV^2$. This is the result of
Ref.~\cite{PlestidWise2024} for the kinematics of the Letter of Intent. The deviation
leaves the $\pm10$ ppm band at $-t\simeq0.04\GeV^2$, so the correction is six times
the budget at the end point and four times at the peak of the integrand. Since the
correction is linear in $\Vone_C$, its uncertainty propagates directly. A $5\%$
uncertainty on $\Vone_C$ shifts the shape by $5.7\times10^{-6}$ at $t_{\min}$, more
than half the budget. Holding the uncertainty of the binding term below the full
10 ppm across the acceptance requires $\Vone_C$ to $9\%$, and holding it below 1 ppm,
so that it uses no more than a tenth of the budget, requires $0.9\%$. The requirement
can be restated in terms of a quantity that an atomic calculation controls directly.
Since $\Vone_A+\langle\hat V_{ee}\rangle_A=-2\epsilon_A$ by the virial theorem, where
$\langle\hat V_{ee}\rangle_A$ is the electron--electron repulsion, the shape coefficient
is $\tfrac{11}{3}\epsilon_A+\Vone_A=\tfrac53\epsilon_A-\langle\hat V_{ee}\rangle_A$, and
$\epsilon_A$ is a sum of measured ionisation energies. The 1 ppm requirement is then
$|\delta\langle\hat V_{ee}\rangle_C|<21\eV$, i.e.\ $6\%$ of
$\langle\hat V_{ee}\rangle_C=340\eV$, which is a routine precision for a correlated
atomic calculation. For a beryllium target the end-point shape correction is
$-3.9\times10^{-5}$, four times the budget, and the corresponding requirements on
$\Vone_{\rm Be}$ are $1.5\%$ for 1 ppm and $15\%$ for the whole budget. The Hartree--Fock value used here
comes from a 1968 tabulation~\cite{Mann1968} and the Thomas--Fermi scaling
$\Vone_A\approx-Z_A^{7/3}\times30\eV$ quoted in Ref.~\cite{PlestidWise2024} reproduces
it only to $20\%$. A modern atomic-structure calculation of $\Vone$ for the actual
target material, with an uncertainty estimate, is therefore a prerequisite for any
MUonE template, whether or not it includes new physics.

For the scalar--pseudoscalar mediator the fractional correction to the free QED cross
section reads
\begin{gather}
    \delta_{\rm SP}(t) = \yoS^2\, R_I(t;\mphi) \nonumber\\
    \qquad + \yoS^4\,\Big[ R_S(t;\mphi) + 9\,R_P(t;\mphi)\Big], \label{eq:delta_muone}
\end{gather}
where $R_I$, $R_S$ and $R_P$ are Eqs.~\eqref{eq:M2_int}--\eqref{eq:M2_P} divided by
Eq.~\eqref{eq:M2_QED} with the couplings stripped, and the factor $9=r^4$ comes from
the benchmark relation. For a light mediator at $t=-0.109\GeV^2$ we find
$R_I=-1.9\times10^{-2}$ and $R_S+9R_P=2.7\times10^2$. The quartic term dominates for
$\yoS\gtrsim10^{-2}$ because the QED amplitude is suppressed by $e^2\approx0.09$ while
the mediator exchange is not, and because the interference is proportional to
$m_em_\mu$ while the squares are not. Requiring $\max_t|\Delta_{\rm SP}(t)|<10^{-5}$
gives
\begin{gather}
    \yoS < 1.14\times10^{-2} \quad (\mphi\lesssim10\MeV), \nonumber\\
    \yoS<1.22\times10^{-2}\quad(\mphi=100\MeV), \label{eq:muone_bound}
\end{gather}
almost independent of the mediator mass below the momentum transfer scale, since a
light mediator exchanged between a muon and an electron produces a contribution whose
$t$ dependence is fixed by the propagator and not by $\mphi$.

We stress that the SM binding correction of Eq.~\eqref{eq:qed_binding} belongs to the
template and not to $\delta_{\rm SP}$. Treating it as part of the deviation that new
physics must compensate would single out a coupling of order $10^{-1}$ at which the
two cancel, but at such a coupling Eq.~\eqref{eq:delta_muone} gives
$\delta_{\rm SP}$ of order $10^{-1}$, four orders of magnitude above the budget.

For the dark photon the correction is
$\delta_{A'}(t)=2\varepsilon^2 t/(t-m_{A'}^2)+\varepsilon^4t^2/(t-m_{A'}^2)^2$. For
$m_{A'}^2\ll|t|$ it reduces to $(1+\varepsilon^2)^2-1$, a constant that drops out of
the shape, so MUonE has no sensitivity to a dark photon with $m_{A'}\ll1\MeV$ in the elastic
channel. The sensitivity peaks when $m_{A'}^2$ is comparable to the accepted range of
$|t|$, and the criterion $\max_t|\Delta_{A'}|<10^{-5}$ gives $\varepsilon<1.0\times10^{-2}$
at $m_{A'}=10\MeV$ and $\varepsilon<2.6\times10^{-3}$ at $m_{A'}=100\MeV$.
Figure~\ref{fig:muone_shape} also shows that the binding correction is not degenerate
with either signal: at their sensitivity limits the new-physics shapes are positive
and rise with $|t|$, while the binding correction is negative and falls.

\subsection{DUNE}
\label{sec:dune}
The DUNE near detector will record $\nu_\mu e\to\nu_\mu e$ events, identified through
the small angle of the recoil electron, and use the total rate to normalise the
neutrino flux~\cite{Marshall2020,DUNE_ND_CDR2021}. The relevant observable is the
total cross section at a given neutrino energy $\omega$, folded with the flux. A
fractional deviation $\delta_{\rm DUNE}$ of the cross section is degenerate with the
flux normalisation, so the sensitivity is set by the projected normalisation
uncertainty, $2\%$ in the analysis of Ref.~\cite{Marshall2020} and possibly $1\%$
with higher statistics~\cite{PlestidWise2024}. The theoretical uncertainty of the SM
$\nu e$ cross section, $0.37\%$~\cite{TomalakHill2020}, is well below either figure
and does not limit the sensitivity.

\begin{figure*}[t]
    \centering
    \includegraphics[width=\textwidth]{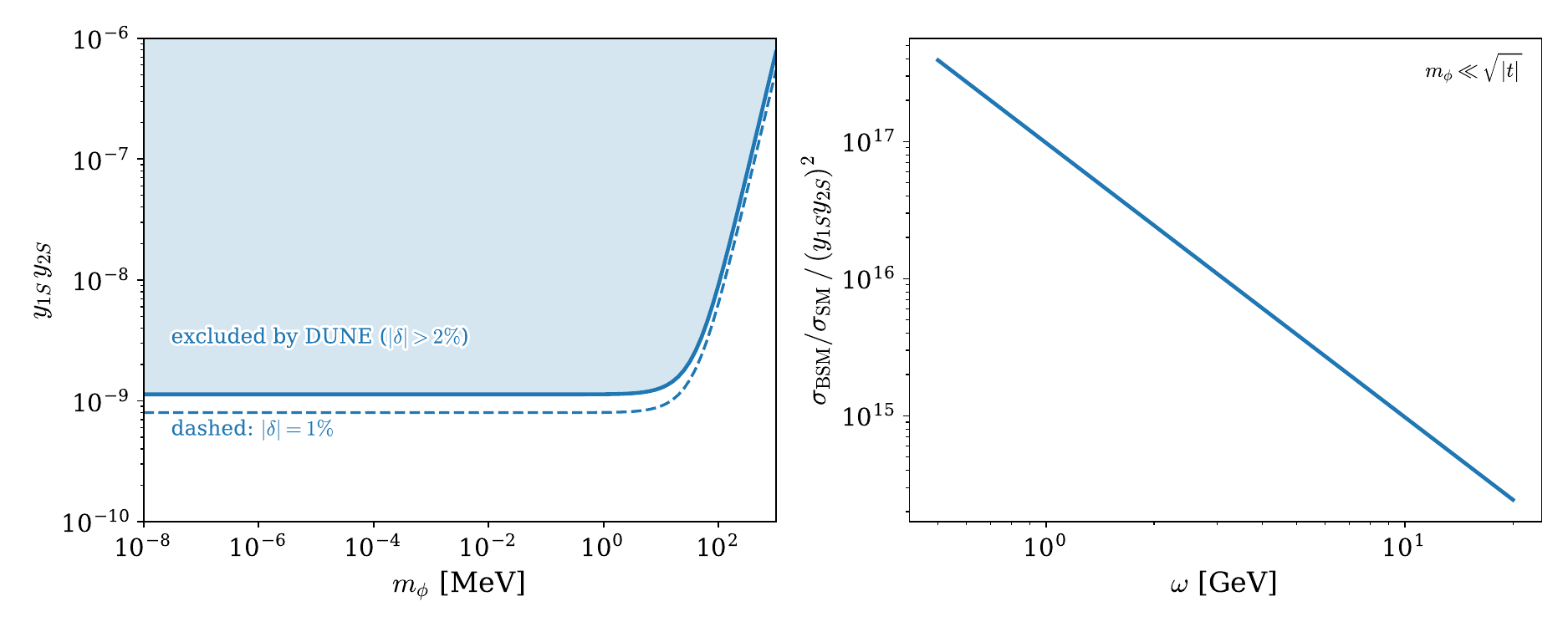}
    \caption{Left: region of the $\yoS\ytS$--$\mphi$ plane in which the total
    $\nu_\mu e$ cross section on argon at $\omega=2.5\GeV$ deviates from the SM by more
    than $2\%$ (solid, shaded) or $1\%$ (dashed), with $y_{iP}=\sqrt3 y_{iS}$. Right:
    the ratio of the new-physics to the SM total cross section per unit
    $(\yoS\ytS)^2$ as a function of the neutrino energy for a light mediator.}
    \label{fig:dune}
\end{figure*}

The SM binding correction on argon is $+6.5\times10^{-5}$, Eq.~\eqref{eq:nu_binding},
and can be neglected at this level. Since the SM amplitude does not interfere with
the scalar and pseudoscalar exchanges for massless neutrinos, the new-physics
contribution is quadratic in the product of couplings. The squared amplitudes for the
two exchanges, with the couplings stripped, are
\begin{equation} \label{eq:M2_nu_S}
    \Sigma_{S,P} = \frac{16}{(q^2-\mphi^2)^2}\Big[(p\cdot p')(k\cdot k') \pm m_e^2(k\cdot k')\Big],
\end{equation}
with the upper sign for the scalar, and the fractional deviation of the total cross
section is
\begin{equation} \label{eq:delta_dune}
    \delta_{\rm DUNE}(\omega) = (\yoS\ytS)^2\,\frac{\int\dd t\,\big[\Sigma_S + 9\,\Sigma_P\big]}{\int\dd t\,\Sigma_{\rm SM}},
\end{equation}
where $\Sigma_{\rm SM}$ is Eq.~\eqref{eq:M2_nu_SM} and the integrals run over
$t_{\min}=-4m_e^2\omega^2/(m_e^2+2m_e\omega)<t<0$. For a light mediator the ratio in
Eq.~\eqref{eq:delta_dune} is $1.56\times10^{16}$ at $\omega=2.5\GeV$, near the peak
of the DUNE flux, and scales as $\omega^{-2}$ because the mediator exchange gives a
cross section falling as $1/\omega$ while the SM one grows as $\omega$
(Fig.~\ref{fig:dune}, right). Requiring $|\delta_{\rm DUNE}|<2\%$ at $\omega=2.5\GeV$
gives
\begin{gather}
    \yoS\ytS < 1.1\times10^{-9}\quad(\mphi\lesssim1\MeV), \nonumber\\
    \yoS\ytS<9\times10^{-9}\quad(\mphi=100\MeV), \label{eq:dune_bound}
\end{gather}
and $8\times10^{-10}$ for a $1\%$ normalisation. The term $m_e^2(k\cdot k')$ in
$\Sigma_{S}$ makes the integrand grow as $1/|t|$ towards $t\to0$ for a light mediator,
so the integral depends logarithmically on the lower cut-off. We cut at
$|t|=10^{-6}\MeV^2$. Moving the cut to $10^{-4}\MeV^2$ changes the bound by
$10^{-4}$ relatively, and an electron-energy threshold of $1\GeV$, closer to what a
selection would impose, strengthens it to $1.06\times10^{-9}$. A proper flux average would weight
lower energies more heavily and strengthen the bound somewhat. It requires the near
detector flux tables and is not attempted here. Since the $\omega$ dependence is a
power law, the bound at any other reference energy follows from
Fig.~\ref{fig:dune}.

\section{Anomalous magnetic moments}
\label{sec:g2}
A neutral spin-0 boson coupled to a charged lepton $\ell$ contributes at one loop to
its anomalous magnetic moment. For couplings diagonal in flavour the contribution
is~\cite{Lindner2018}
\begin{equation} \label{eq:delta_a}
    \Delta a_\ell = \frac{y_\ell^2\, m_\ell^2}{8\pi^2}\int_0^1\dd x\,\frac{x^2\,(1-x\pm1)}{\mphi^2(1-x)+x^2m_\ell^2},
\end{equation}
with the upper sign for a scalar and the lower for a pseudoscalar. We define the two
integrals as $Q_{\ell S}$ and $Q_{\ell P}$,
\begin{gather}
    Q_{\ell S} = \int_0^1\dd x\,\frac{x^2(2-x)}{\mphi^2(1-x)+x^2m_\ell^2}, \nonumber\\
    Q_{\ell P} = -\int_0^1\dd x\,\frac{x^3}{\mphi^2(1-x)+x^2m_\ell^2}, \label{eq:QSP}
\end{gather}
so that with the benchmark relation $\yoP^2=3\yoS^2$ the total contribution of the
scalar--pseudoscalar pair is $\Delta a_\ell = (\yoS^2 m_\ell^2/8\pi^2)(Q_{\ell S}+3Q_{\ell P})$.
For $\mphi\to0$ the integrals give $m_\ell^2Q_{\ell S}\to3/2$ and
$m_\ell^2Q_{\ell P}\to-1/2$, which is why the ratio $r^2=3$ cancels the leading
term. The remainder is fixed by the region $x\sim\mphi/m_\ell$ of the integrand and is
linear in the mediator mass,
\begin{gather}
    m_\ell^2\big(Q_{\ell S}+3Q_{\ell P}\big) = -\pi\,\frac{\mphi}{m_\ell}\Big[1+\mathcal O\Big(\frac{\mphi}{m_\ell}\Big)\Big],
    \nonumber\\
    \Delta a_\ell \simeq -\frac{\yoS^2}{8\pi}\frac{\mphi}{m_\ell}. \label{eq:asymptotic}
\end{gather}
The combination is therefore negative for all $\mphi$, and small only because of the
cancellation. Numerically the integrand has structure at $x\sim\mphi/m_\ell$, which a
fixed-order quadrature over $[0,1]$ steps over when $\mphi\ll m_\ell$. We integrate
with explicit breakpoints at $x=10^{-2},10^{-1},1,10,10^2$ times $\mphi/m_\ell$ and
recover Eq.~\eqref{eq:asymptotic} to four digits at $\mphi=10^{-7}\MeV$. Without the
breakpoints the cancellation between $Q_{\ell S}$ and $3Q_{\ell P}$ is evaluated
incorrectly and the resulting bounds on $\yoS$ come out too weak by one to three
orders of magnitude for $\mphi\ll m_\ell$.

For the dark photon the one-loop contribution is~\cite{Lindner2018}
\begin{gather}
    \Delta a_\ell = \frac{(\varepsilon e)^2 m_\ell^2}{8\pi^2}\,Q_{\ell V}, \nonumber\\
    Q_{\ell V} = \int_0^1\dd x\,\frac{2x^2(1-x)}{m_{A'}^2(1-x)+x^2m_\ell^2}, \label{eq:delta_a_V}
\end{gather}
which reduces to the Schwinger-like value $\Delta a_\ell=\alpha\varepsilon^2/2\pi$ for
$m_{A'}\ll m_\ell$, and which fixes the normalisation of the coupling as $\varepsilon e$.

The measured values are compared with the SM as follows. For the muon the current
SM prediction is $a_\mu^{\rm SM}=116\,592\,033(62)\times10^{-11}$~\cite{gm2update2025}
and the experimental world average, dominated by the final Fermilab result, is
$a_\mu^{\rm exp}=116\,592\,071.5(14.5)\times10^{-11}$~\cite{Muong2_2025}, so that
\begin{equation} \label{eq:Damu}
    \Delta a_\mu = a_\mu^{\rm exp}-a_\mu^{\rm SM} = 38(63)\times10^{-11}.
\end{equation}
There is no anomaly to explain. We require a new-physics contribution to lie within
two standard deviations of the central value, which for the negative contribution of
Eq.~\eqref{eq:asymptotic} means $|\Delta a_\mu^{\rm BSM}|<8.8\times10^{-10}$ and for
the positive dark-photon contribution $\Delta a_\mu^{\rm BSM}<1.6\times10^{-9}$.

For the electron the comparison is limited by the fine-structure constant. Combined
with the SM prediction, the measurement of $a_e$ in Ref.~\cite{Fan2023} corresponds
to a value $\alpha^{-1}=137.035\,999\,166(15)$, whereas the atomic recoil
measurements give
\begin{gather}
    \alpha^{-1}({\rm Cs}) = 137.035\,999\,046(27)~\text{\cite{Parker2018}}, \nonumber\\
    \alpha^{-1}({\rm Rb}) = 137.035\,999\,206(11)~\text{\cite{Morel2020}},
\end{gather}
which disagree with each other by more than five standard deviations. Using
$\partial a_e/\partial\alpha\simeq1/2\pi$, the two determinations imply
\begin{gather}
    \Delta a_e({\rm Cs}) = -1.02(26)\times10^{-12}, \nonumber\\
    \Delta a_e({\rm Rb}) = +0.34(16)\times10^{-12}, \label{eq:Dae}
\end{gather}
of opposite sign. Neither can be used as a bound on its own. We require, as for the
muon, that a new-physics contribution lies within two standard deviations of at least
one determination. For the negative contribution of the scalar--pseudoscalar pair this
is the caesium window, $|\Delta a_e^{\rm BSM}|<1.5\times10^{-12}$, and for the
positive contribution of the dark photon it is the rubidium window,
$\Delta a_e^{\rm BSM}<0.65\times10^{-12}$. Both will sharpen once the discrepancy
between the $\alpha$ measurements is resolved.

With these windows the bounds on $\yoS$ are, for a light mediator,
$\yoS<1.4\times10^{-2}$ from the electron at $\mphi=10^{-7}\MeV$, where the muon
gives no constraint since its bound exceeds $\sqrt{4\pi}$, and $\yoS<2.1\times10^{-5}$ from the electron at $\mphi=1\MeV$
and $\yoS<4.3\times10^{-4}$ from the muon at $\mphi=100\MeV$. For the dark photon,
$\varepsilon<2.4\times10^{-5}$ from the electron for $m_{A'}\ll m_e$ and
$\varepsilon<2.5\times10^{-3}$ from the muon at $m_{A'}=100\MeV$.

\section{Application: sensitivities compared with existing bounds}
\label{sec:results}
\begin{figure}[t]
    \centering
    \includegraphics[width=\columnwidth]{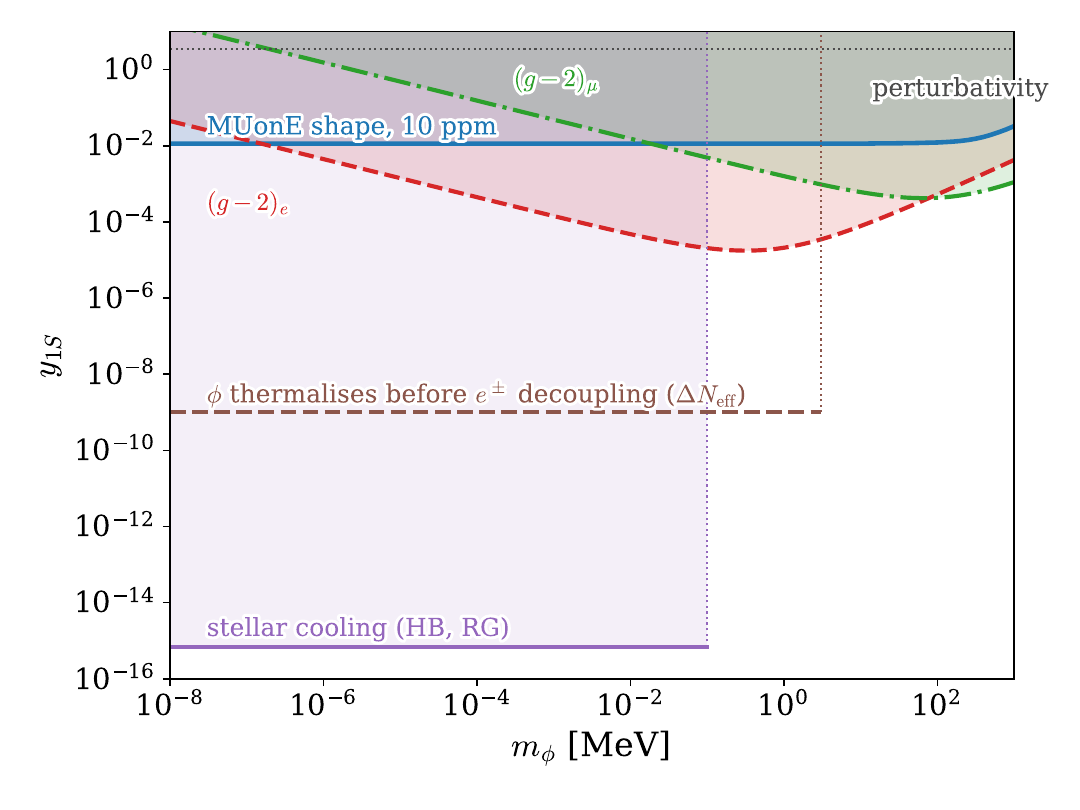}
    \caption{Constraints on the electron coupling of the scalar--pseudoscalar pair
    with $\yoP=\sqrt3\yoS$. Shaded regions are excluded. Blue: MUonE shape criterion
    $\max_t|\Delta|<10^{-5}$, carbon target, $E_\mu=160\GeV$, $\mu^-$. Red dashed:
    $|\Delta a_e^{\rm BSM}|<1.5\times10^{-12}$. Green dot-dashed:
    $|\Delta a_\mu^{\rm BSM}|<8.8\times10^{-10}$. Purple: stellar cooling of
    horizontal-branch and red-giant stars, $\yoS<7\times10^{-16}$ for
    $\mphi\lesssim100\keV$~\cite{HardyLasenby2017,KLZ2017}. Brown dashed: above this
    line the scalar thermalises before $e^\pm$ decoupling for $\mphi$ below a few
    MeV~\cite{KLZ2017}, with a schematic mass boundary. The dotted line is
    $\yoS=\sqrt{4\pi}$. Beam-dump and $B$-factory bounds in the MeV--GeV range are
    not drawn. The MUonE line is a ceiling criterion and the magnetic-moment lines are
    two-sigma windows.}
    \label{fig:y1S}
\end{figure}

Figure~\ref{fig:y1S} collects the constraints on the electron coupling $\yoS$ of the
scalar--pseudoscalar pair. The MUonE sensitivity of Eq.~\eqref{eq:muone_bound} is a
flat line at $\yoS\approx10^{-2}$ up to $\mphi\sim100\MeV$. The $(g-2)_e$ bound is
stronger than MUonE for all $\mphi\gtrsim2\times10^{-7}\MeV$ and reaches
$\yoS\sim2\times10^{-5}$ near $\mphi\sim m_e$. The $(g-2)_\mu$ bound is stronger than
MUonE for $\mphi\gtrsim2\times10^{-2}\MeV$ and dominates above $\sim100\MeV$. The
only region where the MUonE criterion is competitive with the magnetic moments is
$\mphi\lesssim10^{-7}\MeV$, i.e.\ $\mphi\lesssim0.1\eV$. That region is excluded by
many orders of magnitude by other physics. A scalar coupled to electrons with
$\mphi\lesssim100\keV$ is produced resonantly in the plasma of horizontal-branch and
red-giant stars, and the observed cooling rates require $\yoS\lesssim7\times10^{-16}$
in the massless limit~\cite{HardyLasenby2017,KLZ2017}. For $\yoS\gtrsim10^{-9}$ and
$\mphi$ below a few MeV the mediator thermalises with the electron--photon plasma
before $e^\pm$ decoupling and adds to the radiation density at nucleosynthesis and
recombination~\cite{KLZ2017}. A real scalar carries one bosonic degree of freedom
against the $7/8\times2$ of a neutrino species, so if it decouples together with the
neutrinos it contributes $\Delta N_{\rm eff}=4/7$, and more, up to
$(4/7)(11/4)^{4/3}\approx2.2$, if it stays coupled to the electrons through $e^\pm$
annihilation. Both exceed the Planck measurement $N_{\rm eff}=2.99\pm0.17$~\cite{Planck2018}
by more than three standard deviations. Fifth-force tests constrain the same
coupling for $\mphi$ below an eV~\cite{KLZ2017}. We do not draw them, since the
stellar bound already excludes that region by many orders of magnitude. In the range $0.1\MeV\lesssim\mphi\lesssim1\GeV$, electron
beam dumps and the BaBar search for a leptophilic scalar~\cite{BaBar_vis} apply
under assumptions about the decay modes. We do not recast them here since the
magnetic moments already exclude the MUonE region there. We also note that at $\mphi\lesssim1\MeV$ the mediator cannot decay to $e^+e^-$ and
its loop-induced $\gamma\gamma$ width is negligible, so the bounds that assume visible
decays do not apply there and the invisible-decay bounds do. This does not change the
conclusion, which is set by the stellar and cosmological constraints.

The DUNE sensitivity of Eq.~\eqref{eq:dune_bound} constrains the product $\yoS\ytS$
and is shown in Fig.~\ref{fig:dune}. It is not degenerate with the bounds above, since
the neutrino coupling $\ytS$ does not enter the magnetic moments. However, with
$\yoS\lesssim2\times10^{-5}$ at the MeV scale from $(g-2)_e$, a $2\%$ measurement at
DUNE probes $\ytS\lesssim5\times10^{-5}$, and for an ultralight mediator the stellar
bound on $\yoS$ pushes the corresponding $\ytS$ far beyond perturbativity. Light
scalars coupled to neutrinos and electrons are also constrained by solar-neutrino
scattering in Borexino, whose lower energies favour a light mediator, and by general
analyses of $\nu e$ interactions~\cite{Cerdeno2016,Khan2020}. A rate-only estimate
with Eq.~\eqref{eq:delta_dune} at the $^7$Be line, $\omega=0.862\MeV$, with the
$0.19\MeV$ recoil threshold and the $2.7\%$ precision of the Borexino Phase-II $^7$Be
rate~\cite{Borexino2019}, gives $\yoS\ytS\lesssim10^{-12}$ for $\mphi\lesssim0.1\MeV$
($0.9\times10^{-12}$ for $\nu_e$ and $0.4\times10^{-12}$ for $\nu_{\mu,\tau}$, the
solar flux at Earth being a mixture) and $2\times10^{-8}$ at $\mphi=100\MeV$. For a
light mediator this is three orders of magnitude below the DUNE reach, and DUNE
becomes competitive only for $\mphi\gtrsim50\MeV$. The estimate ignores the spectral
fit, the other solar components and the solar-model uncertainty of the $^7$Be flux,
so it is not a recast. A proper one along the lines of Ref.~\cite{Khan2020} is left
for future work.

\begin{figure}[t]
    \centering
    \includegraphics[width=\columnwidth]{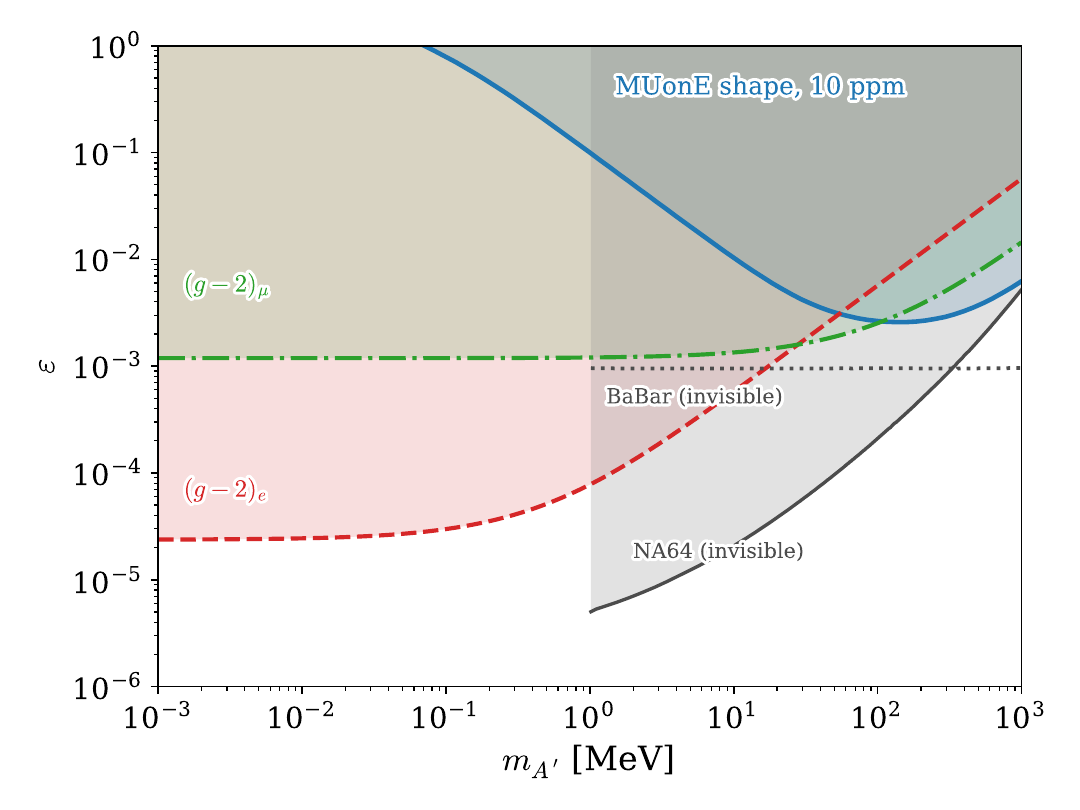}
    \caption{Constraints on the kinetic mixing of a dark photon. Blue: MUonE shape
    criterion $\max_t|\Delta|<10^{-5}$, carbon target, $E_\mu=160\GeV$. For
    $m_{A'}^2\ll|t|$ the dark photon only rescales $\alpha$ and the shape is unaffected.
    The curve starts at $\varepsilon=1$ because the scan stops at the perturbativity
    limit. Red dashed: $\Delta a_e^{\rm BSM}<0.65\times10^{-12}$ (positive
    contribution, rubidium window). Green dot-dashed: $\Delta a_\mu^{\rm BSM}<1.6\times10^{-9}$.
    Grey: 90\% CL limits from invisible-decay searches, NA64 (solid, shaded) and
    BaBar (dotted), digitised from the summary figure of Ref.~\cite{NA64_2023}. The
    MUonE line is a ceiling criterion and the magnetic-moment lines are two-sigma
    windows.}
    \label{fig:dark_photon}
\end{figure}

For the dark photon, Fig.~\ref{fig:dark_photon}, the MUonE sensitivity reaches
$\varepsilon=2.6\times10^{-3}$ near $m_{A'}\simeq140\MeV$. It is weaker than
$(g-2)_e$ for $m_{A'}\lesssim50\MeV$ and than $(g-2)_\mu$ for $m_{A'}\lesssim100\MeV$.
Only above $100\MeV$ does the MUonE criterion give the strongest of the three
bounds. Direct searches for invisible decays cover that range. The 90\% CL limits of
NA64~\cite{NA64,NA64_2023} and BaBar~\cite{BaBar_inv}, digitised from the summary
figure of Ref.~\cite{NA64_2023} and drawn in grey in Fig.~\ref{fig:dark_photon}, are
$\varepsilon<2.1\times10^{-4}$ at $100\MeV$ and $4.9\times10^{-4}$ at $200\MeV$ from
NA64 and $\varepsilon\lesssim0.95\times10^{-3}$ from BaBar over the whole range. At
its best point MUonE is a factor of nine above the NA64 limit and a factor of three
above BaBar. MUonE therefore has no sensitivity to a dark photon that is not already
excluded, in agreement with the conclusions of Refs.~\cite{Masiero2020,DevRodejohann2020}.

For the two models considered the application is therefore a null result. Neither
DUNE nor MUonE can probe a light scalar--pseudoscalar pair or a dark photon in a
region of parameter space that is not already excluded, and there is no viable window
at any mediator mass. What the application does establish is the size of the binding
correction relative to any signal that the template has to accommodate. At MUonE the
SM binding shape correction of $6.4\times10^{-5}$ is six times the budget and larger
than any new-physics shape that survives the magnetic moments. Away from the
ultralight corner the largest surviving shape is below $10^{-9}$, four orders of
magnitude under the binding correction. In the corner $\mphi\lesssim2\times10^{-7}\MeV$,
where $(g-2)_e$ still allows $\yoS$ up to $1.4\times10^{-2}$, the surviving shape
reaches $2.3\times10^{-5}$, a factor of three below the binding correction, and
stellar cooling closes that corner. The
operator dependence of the binding correction, while present at order one in the
coefficients, contributes at the level of $10^{-9}$ and can be ignored. The limiting
systematic for a new-physics template at MUonE is the atomic input $\Vone_C$, which
has to be known to about one per cent, or to $1.5\%$ for a beryllium target.

\section{Conclusion}
\label{sec:conclusion}
In this work we derived a binding-corrected template for new-physics searches in
$\nu_\mu e$ scattering at DUNE and $\mu e$ scattering at MUonE. The atomic binding
correction to any term of the squared amplitude is fixed by two coefficients, which
depend on the Lorentz structure of the operator and on the momentum carried by the
propagator, and by two atomic quantities, the total binding energy $\epsilon_A$ and
the one-body potential $\Vone_A$. We began by reproducing the SM results of
Ref.~\cite{PlestidWise2024} for $\nu e$ and $\mu e$ scattering as special cases. We
then gave the coefficients for the operators generated by a light scalar--pseudoscalar
pair and by a dark photon, with a closed-form derivation for the light pseudoscalar
and numerical values for the others, and found that they differ from the SM ones at
order one, so the correction does not factor out of a template. Since it multiplies
the new-physics piece, the resulting bias is below $10^{-8}$ at MUonE and
$2\times10^{-5}$ at DUNE for any signal compatible with other data. The new-physics
piece of a template can therefore be evaluated with free electrons.

What the template requires is the SM binding correction and its uncertainty. At MUonE
the correction to the shape of the differential cross section is $6.4\times10^{-5}$ at
the end point, six times the target budget and larger than any new-physics signal a
light mediator can produce there. For such a signal to be searched for, or excluded,
the atomic input $\Vone_A$ has to be known to about one per cent, and the value
currently in use rests on a Hartree--Fock tabulation without a quoted uncertainty and
on a Thomas--Fermi scaling that reproduces it to $20\%$. This is the limiting
systematic for a new-physics search at MUonE.

As an application we computed the sensitivities of both experiments to the
scalar--pseudoscalar pair with $\yoP=\sqrt3\yoS$ and to the dark photon, with physical
couplings, the $\nu_\mu$ weak charges and a shape observable for MUonE. MUonE reaches
$\yoS\approx10^{-2}$ and $\varepsilon\approx2.6\times10^{-3}$, and DUNE reaches
$\yoS\ytS\approx10^{-9}$ at a $2\%$ normalisation. Compared with the magnetic moments,
evaluated with the 2025 SM prediction for the muon and with the unresolved
caesium--rubidium discrepancy for the electron, and with stellar cooling and the
radiation density of the early universe, the scattering sensitivities are weaker over
the entire mass range. No region of the parameter space of either model is open to
these experiments and closed to the others.

We have used carbon inputs for the figures and given the beryllium inputs for the
alternative target. We have not carried out the DUNE flux average, and the Borexino
comparison is a rate-only estimate. We leave these, together with a calculation of
$\Vone$ for the MUonE target with a controlled uncertainty, for future work.

\begin{acknowledgments}
HT acknowledges the support of the Development and Promotion of Science and Technology
Talents Project (DPST), the Institute for the Promotion of Teaching Science and
Technology (IPST). This research has received funding support from the NSRF via the
Program Management Unit for Human Resources \& Institutional Development, Research and
Innovation [grant number B39G690007]. CP is supported by Fundamental Fund 2570 of Khon
Kaen University.
\end{acknowledgments}

\bibliography{ref}
\end{document}